\documentclass[twocolumn, prl, amsmath, amssymb, floatfix, superscriptaddress, showpacs]{revtex4-2}

\usepackage{amsmath, graphicx, array}
\usepackage{dcolumn, soul}%

\usepackage{amsthm}
\usepackage[figuresright]{rotating}%
\usepackage{algorithm, algorithmicx, algpseudocode}
\usepackage{listings}%
\usepackage{hyperref}
\usepackage{bm}
\usepackage{physics}
\usepackage{romannum}

\begin{document}

\title{Chiral phonons: lattice angular momentum and beyond}

\author{Hao Xu}
\affiliation{National Laboratory of Solid State Microstructures and School of Physics, Nanjing University; China}

\author{Song Bao}
\email{songbao@nju.edu.cn}
\affiliation{National Laboratory of Solid State Microstructures and School of Physics, Nanjing University; China}
\affiliation{Collaborative Innovation Center of Advanced Microstructures and Jiangsu Physical Science Research Center, Nanjing University; China}

\author{Jinsheng Wen}
\email{jwen@nju.edu.cn}

\affiliation{National Laboratory of Solid State Microstructures and School of Physics, Nanjing University; China}

\affiliation{Collaborative Innovation Center of Advanced Microstructures and Jiangsu Physical Science Research Center, Nanjing University; China}

\affiliation{Jiangsu Key Laboratory of Quantum Information Science and Technology, Nanjing University; China}


\maketitle

{\noindent}Phonons are commonly introduced as spin-zero quasiparticles that transport energy and crystal momentum but carry no internal angular momentum. This picture is incomplete, however. When atoms execute circular or elliptical trajectories, their collective motion can carry angular momentum; phonons can also possess pseudo-angular momentum defined by the transformation of their eigenvectors under discrete crystal rotations.
Vibrational modes possessing either of these properties have commonly been referred to as `chiral phonons'.
The lattice can therefore act as an active reservoir and mediator of angular momentum rather than merely as a heat bath.
This broader view of lattice dynamics has brought chiral phonons to the forefront of condensed-matter research, where they are emerging as a versatile platform for exploring angular-momentum transfer and its coupling to other degrees of freedom.

\begin{figure*}[t]
	\centering
	\includegraphics[width=400pt]{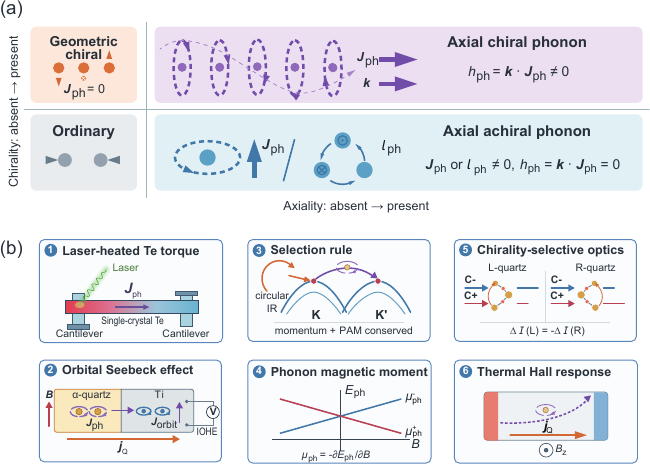}
	\caption{
		(a) Symmetry-based classification of phonons according to two independent properties: axiality and chirality. A phonon is axial when it carries real and/or pseudo-angular momentum, whereas it is chiral when the corresponding displacement pattern or dynamics lacks improper-rotation symmetry. Here, $\bm{J}_{\mathrm{ph}}=\sum_{l\alpha}m_\alpha\bm{u}_{l\alpha}\times\dot{\bm{u}}_{l\alpha}$ denotes the real mechanical angular momentum generated by atomic motion, and $l_{\mathrm{ph}}$ denotes the pseudo-angular-momentum quantum number associated with the rotational eigenvalue of the phonon wavefunction. Geometric chiral phonons carry no angular momentum and are instead identified by an instantaneous displacement pattern that lowers the structural symmetry to a chiral point group, thereby removing all improper rotations. An axial chiral phonon carries angular momentum, while the combination of its rotational motion and propagation dynamically breaks the relevant improper rotational symmetries. For the three-dimensional propagating helical mode illustrated here, the phonon helicity, $h_{\rm ph}=\bm{k}\cdot\bm{J}_{\rm ph}\neq0$, is a pseudoscalar that changes sign under an improper rotation and thereby distinguishes the two handed states. For a more detailed discussion of this classification, see Ref.~\cite{juraschekChiralPhonons2025}.
		(b) A part of experimental phenomena and proposed manifestations associated with `chiral phonons'. (1) Laser heating of a single-crystal Te crossbeam generates an angular-momentum flow and, ultimately, a macroscopic torque. (2) The phonon angular-momentum flow from a chiral quartz crystal is transferred to an adjacent Ti layer and detected through the inverse orbital Hall effect. (3) During intervalley scattering of holes, phonons carrying different pseudo-angular momenta are selectively absorbed. (4) The phonon energy exhibits a magnetic-field response, suggesting an effective phonon magnetic moment. (5) Quartz crystals of opposite handedness exhibit opposite circular dichroism in resonant inelastic X-ray scattering. (6) How phonons are deflected when a heat current is applied, and how this behavior is related to angular momentum and chirality, remain unclear.}
	\label{fig1}
\end{figure*}

The modern field of chiral phonons was initiated by the theoretical work of Zhang and Niu, who first showed that phonons can carry mechanical angular momentum or pseudo-angular momentum~\cite{zhangAngularMomentumPhonons2014,zhangChiralPhononsHighSymmetry2015}.
The helicity-dependent infrared absorption study in monolayer $\mathrm{WSe_2}$ provided experimental evidence that valley-contrasting phonon pseudo-angular momentum and its associated selection rules are experimentally accessible~\cite{zhuObservationChiralPhonons2018}.
Subsequent circularly polarized Raman experiments on the three-dimensional chiral crystal $\alpha$-HgS revealed that the doubly degenerate modes at $\Gamma$ split into phonon branches of opposite chirality at the finite-wavevector point~\cite{ishitoTrulyChiralPhonons2023}. By identifying truly chiral phonons whose angular momentum has a nonzero component along their propagation direction, this work extended the field from two-dimensional valley modes to propagating vibrations in three-dimensional chiral crystals.
This development also raised an interesting question of terminology. Circular polarization and chirality are closely related but not equivalent. As shown in Fig.~\ref{fig1}(a), a recent symmetry-based framework proposes classifying phonon modes according to two complementary attributes—axiality and chirality~\cite{juraschekChiralPhonons2025}.
To avoid ambiguity, hereafter we use the term `chiral phonon' in quotation marks as a broad umbrella term encompassing phonons with axiality and/or chirality.

Within this framework, axial phonons carry mechanical and/or pseudo-angular momentum, encompassing much of the original usage of the term `chiral phonon'. Mechanical phonon angular momentum has been directly measured in chiral Te through a phononic analogue of the Einstein--de Haas effect~\cite{zhangMeasurementPhononAngular2025} [Fig.~\ref{fig1}(b1)]. It can also be transferred across interfaces and converted into spin~\cite{daviesPhononicSwitchingMagnetization2024} or electronic orbital angular momentum~\cite{nabeiOrbitalSeebeckEffect2026} [Fig.~\ref{fig1}(b2)]. By contrast, pseudo-angular momentum is primarily manifested through its conservation in phonon-involved scattering processes~\cite{zhuObservationChiralPhonons2018} [Fig.~\ref{fig1}(b3)].

Mechanical angular momentum can further endow phonons with a magnetic moment. Although the contribution from bare ionic motion is generally small, coupling to spins or crystal-field excitations can substantially enhance the magnetic-field dependence of the phonon energy. This response is characterized by the effective phonon magnetic moment, $\mu_{\rm ph}=-\partial E_{\rm ph}/\partial B$ [Fig.~\ref{fig1}(b4)], which can approach the electronic scale in systems with strong spin-lattice coupling~\cite{wuFluctuationenhancedPhononMagnetic2023}. Such enhancement enables magnetic control of phonons and may facilitate spin- and magnon-phononic devices.

Chirality, in contrast, is determined by the breaking of improper rotational symmetry and allows phonons to distinguish perturbations of opposite handedness. This selectivity can appear as polarization-dependent optical activity~\cite{zengPhotoinducedChiralityNonchiral2025} or phonon circular dichroism in resonant inelastic X-ray scattering~\cite{uedaChiralPhononsQuartz2023} [Fig.~\ref{fig1}(b5)].

By now, the study of `chiral phonons' has made substantial progress on both theoretical and experimental fronts. Theoretical work has clarified the mechanisms by which phonon angular momentum can arise, established appropriate theoretical frameworks, and introduced detailed classifications that distinguish several related but non-identical notions, including axiality and chirality. Experimentally, the field has developed from optical spectroscopy to include momentum-resolved probes such as resonant inelastic X-ray scattering and neutron scattering~\cite{baoMagneticSignatureChiral2026}, as well as transport measurements.
A comprehensive review of these developments is provided in Ref.~\cite{sunRiseChiralPhononics2026}.
Despite this progress, many questions in the field of `chiral phonons' remain unresolved. Here, we highlight three directions that we consider particularly important for future research:

{\bf Coupling mechanism to other degrees of freedom.} Many early studies of `chiral phonons' focused only on the lattice degrees of freedom in nonmagnetic systems, such as semiconducting Te and insulating $\mathrm{SiO_2}$. More recently, the field has expanded to magnetic materials, strongly correlated electron systems and topological materials. This extension is particularly compelling because the angular momentum of axial phonons and, for axial chiral modes, their helicity can couple to spin, charge, orbital and crystal-field degrees of freedom; conversely, coupling an initially ordinary phonon to these degrees of freedom can, under suitable conditions, endow the mode with angular momentum or chirality. Coupling to magnetic order, charge order and other emergent collective states may therefore generate new phenomena while also providing additional means of manipulating phonons using magnetic fields, light, strain or temperature gradients.
Large effective phonon magnetic moments provide a representative example of such coupling. Enhanced phonon magnetic moments have now been observed in a variety of material systems, motivating the proposal of several distinct microscopic mechanisms, including coupling to magnetic or charge degrees of freedom.
Identifying dominant mechanism will require closer integration of microscopic theory with polarization-, momentum-, field- and time-resolved spectroscopic measurements.
In particular, it is essential to go beyond mapping phonon dispersions and to characterize the spectra of other excitations simultaneously, thereby identifying potential couplings between phonons and other degrees of freedom.

	{\bf Transport phenomena.}
From our perspective, two aspects of phonon transport deserve particular attention. The first is the transfer of phonon angular momentum across interfaces. The microscopic pathways mediating this transfer remain under debate, and it is important to determine which form of angular momentum is transferred or converted, together with the relevant timescales and conversion efficiencies. The second is the phonon thermal Hall effect~[Fig.~\ref{fig1}(b6)]. Thermal Hall signals with a likely phononic contribution have been reported in candidate quantum spin liquids, in the pseudogap phase of high-temperature cuprate superconductors and in several nominally nonmagnetic insulators. However, how phonons are scattered or deflected in these systems, and whether the underlying mechanisms are related to phonon angular momentum or chirality, remain unclear. Resolving these issues would deepen our understanding of how phonons, as fundamental quasiparticles in crystalline solids, interact with other degrees of freedom and give rise to unconventional transport, and could also clarify their role in outstanding problems such as high-temperature superconductivity.

	{\bf Applications.}  Future chiral-phonon devices require an integrated scheme for generation, detection and manipulation. Phonon angular momentum or handness can be generated using circularly polarized light or thermal gradients and detected through polarization-resolved spectroscopy, mechanical torque or conversion into electronic spin and orbital signals.
Furthermore, the coupling of `chiral phonons' to other degrees of freedom on the one hand broadens the range of candidate material platforms, and on the other hand enables control through external stimuli, including magnetic fields and strain.
These capabilities could enable the realization of practical spin-phononic, orbitronic and information-processing devices. Realizing these applications, however, will require overcoming several key challenges, including selective excitation, long-range propagation, efficient interfacial conversion, and high-fidelity readout under practical operating conditions.

Overall, the study of `chiral phonons' remains at an early stage, but it already offers substantial scientific value and promising technological prospects. `Chiral phonons' provide a framework for understanding how lattice vibrations can carry, exchange and control angular momentum and handedness, as well as how these properties couple to spins, charges, orbitals and other collective degrees of freedom. Future progress will depend on exploring “chiral phonons” in broader classes of materials, clarifying the microscopic origins of relevant unconventional phenomena, and developing reliable methods to generate, transport, manipulate and read out `chiral phonons', thereby translating their distinctive properties into functional spin-phononic, orbitronic and information technologies.

\section*{FUNDING}
The work was supported by the National Natural Science Foundation of China (NSFC) (Grant No.~12225407), the National Key Projects for Research and Development of China (Grants No.~2024YFA1409200 and No.~2021YFA1400400), the NSFC (Grants No.~12434005 and No.~12404173), the Natural Science Foundation of Jiangsu Province (Grants No.~BK20233001, No.~BK20241251, and No.~BK20241250), the China Postdoctoral Science Foundation (Grants No.~BX20240161 and No.~2024M751367), the Jiangsu Funding Program for Excellent Postdoctoral Talent (Grant No.~2024ZB021), the Xiaomi Young Scholars Technology Innovation Award, and the Fundamental Research Funds for the Central Universities (Grant No.~KG202501).

\end{document}